\documentclass[11pt,a4paper]{article}

\usepackage[utf8]{inputenc}
\usepackage[T1]{fontenc}
\usepackage[british]{babel}
\usepackage{lmodern}
\usepackage{microtype}
\usepackage{amsmath,amssymb,amsthm}
\usepackage{booktabs}
\usepackage{array}
\usepackage{graphicx}
\usepackage[margin=2.5cm]{geometry}
\usepackage[hidelinks]{hyperref}

\newcommand{\NCandidates}{38}
\newcommand{\NIncluded}{25}
\newcommand{\NExcluded}{13}
\newcommand{\NPagesEver}{1{,}108}
\newcommand{\NStalings}{8{,}286}
\newcommand{\NRepairs}{7{,}637}
\newcommand{\PageYears}{6{,}601}
\newcommand{\NBlobs}{135{,}283}
\newcommand{\PctPyTwo}{5.7}
\newcommand{\PctText}{1.97}
\newcommand{\PooledRho}{0.65}
\newcommand{\PooledLo}{0.51}
\newcommand{\PooledHi}{0.85}
\newcommand{\MedianRho}{0.64}
\newcommand{\RERho}{0.66}
\newcommand{\RELo}{0.54}
\newcommand{\REHi}{0.81}
\newcommand{\RETau}{0.49}
\newcommand{\BelowOneText}{Of the \NIncluded{} projects, 20 have $\hat\rho<1$; for 16 the whole interval lies below 1 and for 2 it lies above 1.}
\newcommand{\MedianKMCurrent}{28}
\newcommand{\MedianKMStale}{50}
\newcommand{\WeibullCurrent}{0.53}
\newcommand{\WeibullStale}{0.52}
\newcommand{\ElastCur}{0.47}
\newcommand{\ElastCurLo}{0.44}
\newcommand{\ElastCurHi}{0.49}
\newcommand{\ElastSt}{0.44}
\newcommand{\ElastStLo}{0.42}
\newcommand{\ElastStHi}{0.47}
\newcommand{\RhoEarly}{0.71}
\newcommand{\RhoLate}{0.62}
\newcommand{\NWithin}{17}
\newcommand{\NWithinDecline}{11}
\newcommand{\SensitivityText}{The pooled ratio ranges from 0.45 (broad class coverage) to 0.81 (sweeps count as repairs).}
\newcommand{\MedianDegree}{0.33}
\newcommand{\MaxDegree}{2.64}
\newcommand{\MaxDegreeRepo}{pydantic}
\newcommand{\ValN}{100}
\newcommand{\ValBehav}{78}
\newcommand{\ValBears}{4}
\newcommand{\ValBehavPct}{78}
\newcommand{\ValBearsPct}{4}
\newcommand{\ValBehavLo}{69}
\newcommand{\ValBehavHi}{85}
\newcommand{\ValBearsLo}{2}
\newcommand{\ValBearsHi}{10}
\newcommand{\ValEraText}{By era, to 2014: 29 of 34 behavioural and 3 bearing on the page; 2015--2020: 26 of 33 behavioural and 1 bearing on the page; 2021--2026: 23 of 33 behavioural and 0 bearing on the page.}
\newcommand{\RequiredBA}{40}
\newcommand{\RequiredBALo}{16}
\newcommand{\RequiredBAHi}{104}
\newcommand{\RequiredBAMin}{32}
\newcommand{\SupN}{30}
\newcommand{\SupBehav}{0}
\newcommand{\RecallPages}{12}
\newcommand{\RecallTotal}{64}
\newcommand{\RecallFound}{52}
\newcommand{\RecallPct}{81}

\newtheorem{definition}{Definition}
\newtheorem{proposition}{Proposition}

\newtheorem{theorem}{Theorem}
\newtheorem{corollary}{Corollary}
\theoremstyle{definition}

\theoremstyle{remark}
\newtheorem*{remark}{Remark}

\newcommand{\cole}{\mathrm{Wc}}
\newcommand{\F}{\mathcal{F}}
\newcommand{\Pg}{\mathcal{P}}

\title{When Does Documentation Survive?\\[4pt]
\large A Persistence Threshold for Documentation, and What Version Control Can Measure of It}
\author{Michael Leznik\\ \small Scientific Sentiment Ltd}
\date{December 2026}

\begin{document}
\maketitle

\begin{abstract}
Documentation drifts out of agreement with the code it describes, and documentation that misleads costs its readers time. We ask how fast documentation must be maintained, relative to the rate at which its code changes, for it to keep positive value. We measure documentation value as the time it saves a competent reader, in a unit we call the \emph{cole}. In a mean-field model of documentation decay with contagion between documents, the answer is a persistence threshold $\rho^\ast = (b/a)\bigl(1+\kappa a/(a+b)\bigr)$ on the maintenance ratio, where $b/a$ is the harm of a misleading page relative to the benefit of a current one and $\kappa$ is a contagion coefficient. The threshold is never below $b/a$ and rises with the interdependence of documents. On a network of documents it depends, to first order, only on the mean number of links per document. We then ask what version control can measure. We reconstruct, for every hand-written documentation page of \NIncluded{} Python projects, the history of its exposure to behavioural changes in the code it cites, linking each version of a page to the code as it stood when that version was written. The observable is the ratio $\hat\rho$ of repair and exposure rates, which in practice equals the odds of a page being in agreement with its code rather than flagged as exposed. Pooled across projects $\hat\rho = \PooledRho$ (95\% interval \PooledLo--\PooledHi). Pages that cite more code are exposed more often, but within projects they are also repaired more often, almost in proportion. In a validation sample, \ValBehavPct\% of flagged changes were behavioural but only \ValBearsPct\% bore on what the page says. Because only that fraction of flagged pages can mislead, the observed ratios would place even the least-maintained project below the persistence threshold, absent contagion, only if a misleading page cost a reader more than about \RequiredBAMin{} times what a current page saves. The parameters that place the threshold concern readers and cannot be identified from version control; we describe the experiment that would measure them.
\end{abstract}


\section{Introduction}

Documentation is assessed, when it is assessed at all, by whether it exists. A page that was accurate three releases ago exists, and a reader who trusts it will be misled. Engineers report that they rarely update documentation \cite{lethbridge2003}; documentation that is out of sync with the rest of a system is a recurring category of documentation issue \cite{aghajani2019}; and obsolete and incorrect content are among the problems developers rank as blocking \cite{uddin2015}. Research on the co-evolution of code and its documentation has shown, project by project, how often the two drift apart \cite{fluri2007,fluri2009,wen2019,tan2024}.

What is missing is an account of the dynamics. Documentation is written, code changes, documentation is repaired, code changes again. The practical question is not whether a given page is stale today but whether repair keeps pace with change well enough for documentation to remain worth having. This paper poses that question in a simple model, answers it there, and then asks how much of the answer can be measured from the history of a repository. The second part turns out to be the harder, and an initial version of this work overstated what the data show; the measurement and its limits are therefore described in some detail.

The contributions are as follows.
\begin{enumerate}
\item \emph{A threshold.} In a mean-field model of documentation decay with contagion, documentation keeps positive value in the long run if and only if the maintenance ratio exceeds $\rho^\ast$, given in closed form. It is not a phase transition: the model has a unique, globally stable equilibrium, and $\rho^\ast$ is the point at which that equilibrium crosses the break-even level of staleness. On a network of documents, $\rho^\ast$ depends to first order only on the mean degree (Section~\ref{sec:model}).
\item \emph{A measurement.} We reconstruct exposure spells for every hand-written page from mainline history, with linkage resolved against the code at each page version and a change detector that compares normalised syntax trees (Section~\ref{sec:estimation}).
\item \emph{Limits.} We show what the observable is, namely the odds of agreement against exposure, how its components depend on citation density, and that the parameters placing the threshold are properties of readers that version control cannot identify. We give the condition under which the observed ratios would place a project below the threshold (Sections~\ref{sec:estimation} and~\ref{sec:empirical}).
\item \emph{Estimates.} For \NIncluded{} Python projects we report exposure and repair rates, their dependence on citation density, their change over time within projects, and a validation of the exposure criterion against what the pages say (Section~\ref{sec:empirical}), and draw out their practical implications for budgeting, writing and justifying documentation (Section~\ref{sec:practice}).
\end{enumerate}

\section{Related work}
\label{sec:related}

\paragraph{How documentation fails.} Lethbridge, Singer and Forward found that software engineers rarely update documentation other than testing and quality documents, and also that out-of-date documentation remains useful in many circumstances: 81\% of the 45 survey respondents agreed that documentation can be useful even when it is not up to date \cite{lethbridge2003}. Aghajani et al.\ built a taxonomy of 162 types of documentation issue from 878 artefacts drawn from mailing lists, Stack Overflow, issue trackers and pull requests; up-to-dateness, a document being out of sync with other parts of a system, is one of its information-content categories, covering 190 artefacts \cite{aghajani2019}, and a follow-up surveyed practitioners on which of these issues matter to them \cite{aghajani2020}. Uddin and Robillard found that content problems were the most frequent and most severe failures of API documentation, with obsolete content among those ranked as blockers \cite{uddin2015}.

\paragraph{Co-evolution and inconsistency.} Fluri, W\"ursch and Gall found that 97\% of comment changes in three open-source systems occur in the same revision as the associated code change \cite{fluri2007}; across eight systems, code and comments co-evolved in 90\% of cases in six, but API changes and their comments did not, the comments being updated later \cite{fluri2009}. Wen et al.\ mined 1.3 billion syntax-tree-level changes from 1,500 systems to determine which code changes trigger comment updates \cite{wen2019}. Ratol and Robillard detect comments made fragile by identifier renames \cite{ratol2017}, and Zhou et al.\ detect API documentation directives inconsistent with the code they describe \cite{zhou2017}. Tan, Wagner and Treude flag references in repository documentation to code elements that no longer exist, and find such references at some point in the history of 82.3\% of popular GitHub projects \cite{tan2024}. Our exposure criterion includes the removal of a cited element as one kind of change, but also flags any other behavioural change, and so is far more liberal than theirs. These studies concern comments and references; the documentation studied here sits in separate files.

\paragraph{Maintaining documentation.} Dagenais and Robillard studied how open-source contributors create and evolve documentation \cite{dagenais2010} and proposed recommending documentation updates from traceability links between code and documents \cite{dagenais2014}. Their links are the same object as our linkage map. Lehman's laws state that a program in real-world use must be continually adapted or become progressively less satisfactory \cite{lehman1980}; the threshold below is a quantitative statement of that kind for documentation.

\paragraph{Contagion with an external source.} Our model is a susceptible--infected--susceptible process in which nodes also become infected spontaneously. Without the spontaneous term, the epidemic threshold on a network is governed by the spectral radius of its adjacency matrix \cite{pastorsatorras2001,wang2003,chakrabarti2008}. With it, as in the $\varepsilon$-SIS model of Van Mieghem and Cator, the absorbing healthy state disappears and the sharp threshold is blurred \cite{vanmieghem2012}. The threshold we study is of a different kind: a level crossing of the equilibrium, not the onset of an epidemic.

\paragraph{Position.} We are not aware of work that treats documentation persistence as a threshold problem or estimates maintenance relative to change from repository history. This statement rests on a targeted search, not a systematic review.

\section{Documentation value}
\label{sec:value}

\subsection{Value as a set function on documents}

Let $\Omega$ be the finite set of artefacts of a software system and $\F$ the $\sigma$-algebra generated by its partition into modules; $\F$ fixes which parts of the system a reader may set out to understand. Let $\Pg$ be the set of documentation pages.

\begin{definition}[Documentation value]
For a target $A\in\F$ and a set of pages $D \subseteq \Pg$, let $T_D(A)$ be the time a competent new reader requires to reach working understanding of $A$ when given $D$. The value of $D$ for $A$ is $v_A(D) = \mathbb{E}[\,T_\varnothing(A) - T_D(A)\,]$, in reader-hours, the expectation taken over competent new readers.
\end{definition}

For fixed $A$, $v_A$ is a set function on $2^{\Pg}$ with $v_A(\varnothing)=0$: a cooperative game in the sense of game theory. It is not in general monotone and may be negative, because a page that misleads lengthens $T_D$. It is estimable in principle by randomising which pages readers receive. Two familiar effects make it non-additive.

\emph{Redundancy.} If two pages explain the same concept, a reader given both saves little more than a reader given one, so $v_A(\{p,q\}) < v_A(\{p\}) + v_A(\{q\})$.

\emph{Complementarity.} A glossary saves little on its own, but shortens the reading of every page that uses its terms, so $v_A(\{g\}\cup D) > v_A(\{g\}) + v_A(D)$.

Additive approximations of such games, and $2$-additive ones that retain pairwise interactions, are standard \cite{grabisch1997}, and the Choquet integral aggregates non-additive set functions where additivity fails \cite{choquet1954,schmeidler1989}. The model of Section~\ref{sec:model} uses the additive approximation, $v(D) = \sum_{p\in D} v(\{p\})$, with each current page worth $a$ and each misleading page $-b$. Interactions between pages enter the model only through the dynamics, as contagion, and not through the value functional. A model with a $2$-additive value functional is left open (Section~\ref{sec:open}).

\begin{remark}
Pages that record decisions, rejected alternatives or manual procedures have value and describe no code. Any measurement anchored to code, including ours, cannot see them.
\end{remark}

\subsection{The cole}

We name a unit of documentation value. One \emph{cole}, symbol $\cole$, is a fixed number $c_W$ of reader-hours saved, set by measuring the value of a reference body of documentation for a reference module and thereafter fixed by convention. The cole is a rescaled reader-hour, in the way that a person-month is a rescaled person-hour; it adds a common name and a reference point, not a new physical dimension. It is named after William Cole, whose documentation practice motivated this work.\footnote{SI convention for units named after people: lower case when written in full, capital symbol. The symbol C is taken by the coulomb, hence $\cole$.} Only the ratio $b/a$ enters the results below, so nothing depends on the choice of unit.

\section{A persistence threshold}
\label{sec:model}

\subsection{Model}

Consider $N$ pages and let $s(t)$ be the fraction that are stale, in the sense of misleading. We assume that each current page becomes stale at base rate $c > 0$ through changes to its code; that, in the mean-field approximation, dependence on stale pages multiplies this rate by $1+\kappa s$ with $\kappa \ge 0$; that each stale page is repaired at rate $m \ge 0$; and that current pages are worth $a > 0$ and stale pages $-b$, $b > 0$. Then
\begin{equation}
\label{eq:model}
\frac{ds}{dt} = F(s) := c(1-s)(1+\kappa s) - ms, \qquad V(s) = N[a(1-s) - bs],
\end{equation}
and value is positive exactly when $s < s_c := a/(a+b)$. Write $\rho = m/c$.

\subsection{Results}

\begin{proposition}[Unique stable state]
\label{prop:unique}
For $m>0$, \eqref{eq:model} has exactly one equilibrium $s^\ast \in (0,1)$,
\[
s^\ast = \frac{(\kappa-1-\rho)+\sqrt{(\kappa-1-\rho)^2+4\kappa}}{2\kappa} \;\;(\kappa>0), \qquad s^\ast=\frac{1}{1+\rho}\;\;(\kappa=0),
\]
every solution with $s(0)\in[0,1]$ converges monotonically to it, and $s^\ast$ is strictly decreasing in $\rho$.
\end{proposition}

\begin{proof}
$F(0)=c>0$ and $F(1)=-m<0$. For $\kappa=0$, $F$ is affine with root $1/(1+\rho)$. For $\kappa>0$, $F(s)=0$ is equivalent to $\kappa s^2-(\kappa-1-\rho)s-1=0$, whose roots have product $-1/\kappa<0$, so exactly one is positive. Since $F>0$ on $[0,s^\ast)$ and $F<0$ on $(s^\ast,1]$, solutions of the scalar autonomous equation move monotonically to $s^\ast$. For fixed $s\in(0,1]$, $F(s)$ is strictly decreasing in $m$, so the sign change of $F$ moves strictly left as $\rho$ increases.
\end{proof}

\begin{theorem}[Persistence threshold]
\label{thm:threshold}
Let $\rho^\ast = (b/a)\bigl(1+\kappa a/(a+b)\bigr)$. For every initial state of positive value, $s_0<s_c$: if $\rho>\rho^\ast$, value stays positive for all time and converges to $V(s^\ast)>0$; if $\rho<\rho^\ast$, value becomes non-positive at the finite time $\tau=\int_{s_0}^{s_c}ds/F(s)$; if $\rho=\rho^\ast$, value stays positive but converges to zero.
\end{theorem}

\begin{proof}
By Proposition~\ref{prop:unique}, $s^\ast<s_c$ if and only if $\rho$ exceeds the value at which $F(s_c)=0$. Solving $c(1-s_c)(1+\kappa s_c)=ms_c$ with $(1-s_c)/s_c=b/a$ gives $\rho^\ast$. If $\rho>\rho^\ast$, solutions starting below $s_c$ converge to $s^\ast<s_c$ without reaching $s_c$. If $\rho<\rho^\ast$, $F>0$ on $[s_0,s_c]$, and separating variables gives $\tau$, finite because $F$ is continuous and positive on a compact interval. If $\rho=\rho^\ast$, $s$ approaches $s_c$ monotonically without reaching it.
\end{proof}

The threshold is not a bifurcation. The equilibrium is unique and globally stable for every parameter value, and varies continuously with $\rho$; $\rho^\ast$ marks where it crosses the break-even staleness $s_c$. We call it a persistence threshold rather than a critical point.

\begin{corollary}
\label{cor:nonuniversal}
$\rho^\ast\ge b/a$, with equality if and only if $\kappa=0$, and $\rho^\ast$ is strictly increasing in $\kappa$ and in $b/a$.
\end{corollary}

\begin{proof}
$\rho^\ast - b/a = \kappa b/(a+b) \ge 0$, and both factors of $\rho^\ast$ increase in $\kappa$ and in $b/a$.
\end{proof}

\begin{figure}[t]
\centering
\includegraphics[width=0.48\textwidth]{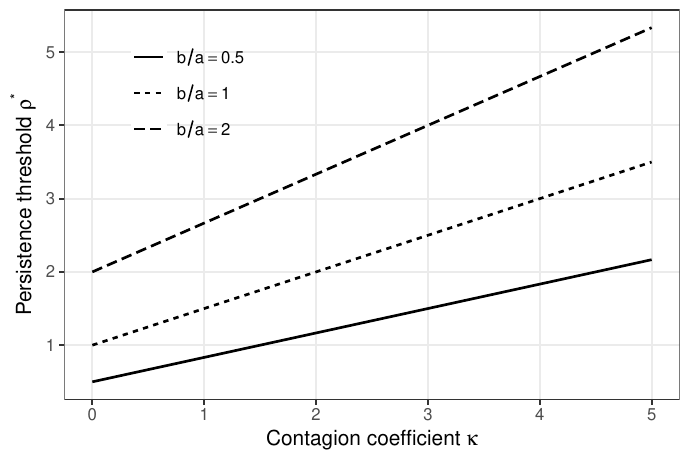}\hfill
\includegraphics[width=0.48\textwidth]{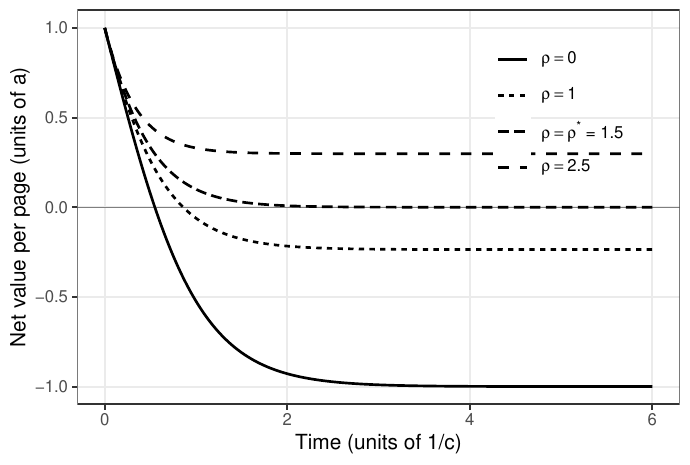}
\caption{Left: persistence threshold $\rho^\ast$ against $\kappa$ for three harm-to-benefit ratios. Right: net value per page from an initially current state, $a=b$, $\kappa=1$, so that $\rho^\ast=1.5$.}
\label{fig:model}
\end{figure}

Contagion is strong when pages depend on one another, through a shared glossary or cross-references: the complementarity that makes documentation valuable also raises the maintenance it needs (Figure~\ref{fig:model}).

\begin{proposition}[Tolerable harm ratio]
\label{prop:tolerable}
For $\rho>0$ and $\kappa\ge0$, value stays positive with a positive limit if and only if $b/a<r_{\max}(\rho,\kappa)$, where $r_{\max}(\rho,\kappa)=\tfrac12\bigl[-(1+\kappa-\rho)+\sqrt{(1+\kappa-\rho)^2+4\rho}\bigr]$. In particular $r_{\max}(\rho,0)=\rho$, and $r_{\max}$ decreases in $\kappa$.
\end{proposition}

\begin{proof}
With $r=b/a$, $\rho^\ast=r(1+\kappa/(1+r))$ is strictly increasing in $r$ from $0$, so $\rho>\rho^\ast$ if and only if $r$ is below the positive root of $r^2+(1+\kappa-\rho)r-\rho=0$. Monotonicity in $\kappa$ follows from Corollary~\ref{cor:nonuniversal}.
\end{proof}

\begin{proposition}[Half-life]
\label{prop:halflife}
Under neglect ($m=0$), initially current documentation reaches zero value at $\tau_0=\frac{1}{c(1+\kappa)}\ln\frac{1+\kappa s_c}{1-s_c}$, which is $(\ln 2)/c$ when $a=b$ and $\kappa=0$.
\end{proposition}

\begin{proof}
With $m=0$, $1/[(1-s)(1+\kappa s)]=(1+\kappa)^{-1}[(1-s)^{-1}+\kappa(1+\kappa s)^{-1}]$; integrate from $0$ to $s_c$.
\end{proof}

\subsection{Pages that are exposed but not misleading}

A change to code a page cites need not make the page misleading. Suppose a measurement flags pages as \emph{exposed} at rate $c$ and records repair at rate $m$, but only a fraction $\pi$ of exposed pages actually mislead, the rest remaining as good as current.

\begin{proposition}[Partial misleadingness]
\label{prop:partial}
With $\kappa=0$, value stays positive if and only if $\rho > \pi(1+b/a)-1$. Equivalently, a project with observed ratio $\rho$ is below the threshold only if $b/a > (1+\rho)/\pi - 1$.
\end{proposition}

\begin{proof}
With exposed fraction $s$, value is $a(1-\pi s) - b\pi s$, positive when $s<s_c/\pi$. With $\kappa=0$ the equilibrium is $s^\ast=1/(1+\rho)$, and $1/(1+\rho)<a/(\pi(a+b))$ rearranges to the stated inequalities.
\end{proof}

This is the form in which the threshold meets data: the observable ratio concerns exposure, and $\pi$ converts exposure into harm.

\subsection{The form of contagion}

The model multiplies the code-driven staling rate by $1+\kappa s$, so contagion scales with $c$. If instead stale pages mislead their dependants at a rate $\beta$ independent of code change, the drift term becomes $c(1-s)+\beta s(1-s)$, and the same derivation gives $\rho^\ast=(b/a)\bigl(1+(\beta/c)\,a/(a+b)\bigr)$: the threshold has the same form with $\kappa=\beta/c$, but now depends on $c$ as well as on $m/c$, and is higher in slowly changing systems. Which form is right is an empirical question about readers.

\subsection{Networks of pages}

Let pages form a directed graph with adjacency matrix $A$, where $A_{ij}=1$ if page $i$ depends on page $j$, let $k_i=\sum_j A_{ij}$, and let staleness spread along edges:
\begin{equation}
\label{eq:network}
\frac{ds_i}{dt}=c(1-s_i)\Bigl(1+\beta\sum_j A_{ij}s_j\Bigr)-ms_i .
\end{equation}

\begin{proposition}[First-order network threshold]
\label{prop:network}
To first order in $\beta$, the mean staleness at equilibrium of \eqref{eq:network} equals that of the mean-field model with $\kappa=\beta\bar k$, where $\bar k$ is the mean out-degree. Hence the persistence threshold of the network depends on $A$, to first order, only through $\bar k$. On a regular graph the mean-field equilibrium is an exact equilibrium of the network model.
\end{proposition}

\begin{proof}
At $\beta=0$ every page has $s_i=s_0=1/(1+\rho)$. Writing $s_i=s_0+\beta\delta_i+O(\beta^2)$ and collecting first-order terms in the equilibrium condition gives $-(c+m)\delta_i+c(1-s_0)s_0k_i=0$, so $\delta_i=(1-s_0)s_0k_i/(1+\rho)$ and the mean is $s_0+\beta(1-s_0)s_0\bar k/(1+\rho)$. The mean-field model with $\kappa=\beta\bar k$ has the same expansion, being the special case $k_i\equiv\bar k$. On a $k$-regular graph the symmetric state $s_i\equiv s$, with $s$ the mean-field equilibrium for $\kappa=\beta k$, solves \eqref{eq:network} exactly.
\end{proof}

The spectral radius, which governs epidemic thresholds without a spontaneous term, plays no first-order role here. Numerically the first-order result is accurate well beyond small $\beta$: with $a=b$ and $\beta=0.5$, the star $K_{1,4}$ and the cycle $C_5$ have the same spectral radius but thresholds $1.403$ and $1.500$, against mean-field values $1.400$ and $1.500$ from their mean degrees.

\section{Measurement from version control}
\label{sec:estimation}

\subsection{Mainline history}

We follow each repository's first-parent history of its default branch, diffing merge commits against their first parent, so that each event is dated by when it reached the mainline. A pull request that changes code and documentation in separate commits then lands as one event. Landing times are made non-decreasing. Renames of code files and pages are followed with git's similarity detection, including renames combined with edits.

\subsection{Linkage}

Every version of every hand-written page is linked to the code elements it names, resolved against the code as it stood when that version landed. References are recognised in Sphinx and MyST cross-reference roles, mkdocs cross-reference links, dotted names beginning with the package name, and names imported from the package in examples. Links follow module renames until the page is next edited, when they are resolved afresh. Pages containing generated reference directives (autodoc, mkdocstrings) are excluded while they contain them, because their content is produced from the code's docstrings; changelogs, release notes, version announcements, migration guides and similar pages are excluded by name. A page contributes exposure only while it has at least one link.

\subsection{Change detection}

A mainline commit changes a code element if the element's normalised syntax tree changes or the element is removed. Normalisation removes docstrings and other bare strings, comments, formatting, annotations on function signatures and local variables, class-level annotations in classes that do not declare fields, calls to \texttt{typing.cast}, and \texttt{TYPE\_CHECKING} blocks; in decorated classes and classes derived from field-declaring bases (such as \texttt{BaseModel}, \texttt{NamedTuple} and \texttt{TypedDict}) annotations are kept, because they define behaviour. A change to a module-level name changes the elements of that module that use it. Creating a file is not a change, and an element that disappears from one file and reappears unchanged in another in the same commit has moved, not changed. Python~2 sources are parsed after a small set of syntactic rewrites (\PctPyTwo\% of the \NBlobs{} source versions); the remaining \PctText\% fall back to a textual comparison, and a file whose parse mode changes between versions is skipped for that commit.

\subsection{Exposure, repair and the observable}

A page is \emph{current} from its first linked version. It becomes \emph{exposed} at the first mainline commit that changes an element it cites without also editing the page, where a citation of a class covers its body and constructor (narrow coverage, the primary definition) or also its methods (broad coverage). It becomes current again at its next edit, unless the edit belongs to a documentation sweep, a commit touching ten or more linked pages, which we do not count as repair. With $n_{cs}$ exposures over $T_c$ page-years current and $n_{sc}$ repairs over $T_s$ page-years exposed, the estimators are $\hat c = n_{cs}/T_c$, $\hat m = n_{sc}/T_s$ and $\hat\rho=\hat m/\hat c$.

Two properties of this observable matter for interpretation. First, exposures and repairs alternate on each page, so $n_{sc}$ equals $n_{cs}$ or $n_{cs}-1$, and
\[
\hat\rho=\frac{T_c}{T_s}\cdot\frac{n_{sc}}{n_{cs}}\approx\frac{T_c}{T_s}:
\]
the estimate is in practice the odds of a page being current rather than exposed. This is what the model's equilibrium relation $s^\ast=1/(1+\rho)$ predicts when $\kappa=0$, so $\hat\rho<1$ says no more and no less than that pages spend more than half their linked time exposed. Second, a page is exposed when any element it cites changes, so $\hat c$ is the rate of a union of events and rises with the number of elements cited. We report the dependence directly (Section~\ref{sec:strata}).

\subsection{Inference}

Exposures are clustered in time, since one commit can expose many pages at once. Intervals for a project are therefore percentile intervals from a block bootstrap that resamples calendar quarters \cite{efron1979}; pooled intervals resample projects and then quarters within them. We also report a DerSimonian--Laird random-effects summary of the log ratios, the Kaplan--Meier median time from currency to exposure \cite{kaplan1958}, and results under six alternative definitions.

\begin{remark}
The contagion coefficient is not identified from these data. The state of a page is a function of the commits that touch it or the elements it cites, and does not depend on the state of any other page, so any association between neighbouring pages' exposure reflects correlated commits. Contagion, like $b/a$ and $\pi$, is a property of readers.
\end{remark}

\section{Empirical study}
\label{sec:empirical}

\subsection{Corpus}

We considered \NCandidates{} widely used open-source Python projects with hand-written documentation in their repositories, chosen by the author to span web frameworks, HTTP clients, data libraries, testing and documentation tooling, and terminal libraries; the selection was not systematic. Histories were retrieved on 25 December 2026. Projects are included if at least ten pages are linked to code at the most recent commit, a threshold chosen after an initial run and not changed since. In all, \NIncluded{} projects are included (Table~\ref{tab:corpus}); in the other \NExcluded{}, few hand-written pages name code in forms the linkage resolves, or most pages that do are generated reference pages. The included projects contribute \NPagesEver{} pages that were linked at some time, \PageYears{} page-years of exposure, \NStalings{} exposures and \NRepairs{} repairs.

\begin{table}[t]
\centering
\small
\begin{tabular}{@{}lrrrrr@{}}
\toprule
Project & Since & Commits & Pages ever linked & Linked now & Mean degree \\
\midrule
aiohttp & 2013 & 8280 & 32 & 24 & 0.04 \\
anyio & 2018 & 1477 & 15 & 12 & 0.50 \\
attrs & 2015 & 1827 & 21 & 10 & 0.20 \\
cattrs & 2016 & 907 & 20 & 10 & 1.50 \\
celery & 2009 & 8318 & 46 & 27 & 0.11 \\
click & 2014 & 1395 & 44 & 27 & 0.33 \\
dask & 2014 & 6362 & 52 & 30 & 0.27 \\
django-rest-framework & 2010 & 4689 & 38 & 31 & 0.10 \\
falcon & 2012 & 1835 & 15 & 10 & 0.00 \\
flask & 2010 & 2283 & 59 & 43 & 1.02 \\
httpx & 2019 & 1421 & 22 & 18 & 0.94 \\
litestar & 2021 & 3165 & 68 & 51 & 0.96 \\
marshmallow & 2013 & 2164 & 18 & 14 & 0.43 \\
pydantic & 2017 & 4491 & 74 & 36 & 2.64 \\
pyramid & 2008 & 5232 & 117 & 48 & 0.04 \\
pytest & 2007 & 7961 & 42 & 34 & 0.03 \\
rich & 2019 & 1739 & 22 & 22 & 0.00 \\
scrapy & 2009 & 5882 & 66 & 17 & 0.12 \\
sphinx & 2007 & 7875 & 56 & 37 & 0.27 \\
sqlalchemy & 2005 & 14110 & 66 & 50 & 0.40 \\
starlette & 2018 & 1676 & 24 & 16 & 0.44 \\
structlog & 2013 & 1834 & 37 & 17 & 2.41 \\
textual & 2021 & 2681 & 55 & 44 & 1.43 \\
typer & 2019 & 1778 & 38 & 33 & 0.33 \\
xarray & 2013 & 5247 & 61 & 29 & 0.03 \\
\bottomrule
\end{tabular}
\caption{Included projects: year of first mainline commit, mainline commits, pages ever linked, pages linked at the most recent commit, and mean number of links to other linked pages.}
\label{tab:corpus}
\end{table}

\subsection{Placebo}

Linkage uses no information from after the time of each page version, so estimates for any period should not depend on when the analysis is run. We checked this by re-running four long-lived projects with history truncated at the end of 2016. For every year up to the last complete year before truncation, the yearly estimates are identical to those of the full run; the pooled estimates over those years differ only through the censoring of spells still open at truncation (Table~\ref{tab:placebo}). An earlier version of the estimator, which resolved all links against the most recent code, failed this test.

\begin{table}[t]
\centering
\small
\begin{tabular}{@{}lcrr@{}}
\toprule
Project & Years & Full history & Truncated 2016 \\
\midrule
celery & to 2015 & 0.580 & 0.580 \\
flask & to 2014 & 0.440 & 0.440 \\
pyramid & to 2015 & 0.526 & 0.526 \\
scrapy & to 2015 & 0.951 & 0.951 \\
\bottomrule
\end{tabular}
\caption{Placebo test. $\hat\rho$ over all complete years before the truncation date, from the full history and from history truncated at the end of 2016.}
\label{tab:placebo}
\end{table}

\subsection{Exposure and repair}

\begin{figure}[t]
\centering
\includegraphics[width=0.72\textwidth]{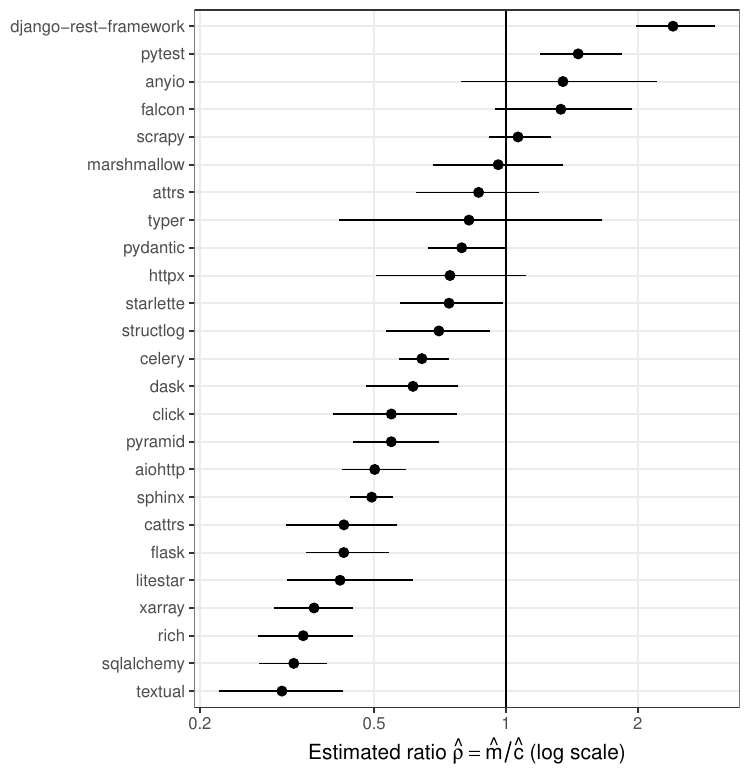}
\caption{Estimated ratio by project with 95\% block-bootstrap intervals. The vertical line is $\hat\rho=1$, at which a page spends half its linked time exposed.}
\label{fig:rho}
\end{figure}

Table~\ref{tab:results} and Figure~\ref{fig:rho} give the estimates. Pooled across projects $\hat\rho=\PooledRho$ (95\% interval \PooledLo--\PooledHi); the random-effects summary is \RERho{} (\RELo--\REHi), with between-project standard deviation \RETau{} on the log scale; the median project is at \MedianRho. \BelowOneText{} The median time from a page being current to its first exposure is \MedianKMCurrent{} days, and the median time from exposure to repair is \MedianKMStale{} days.

\begin{table}[t]
\centering
\footnotesize
\setlength{\tabcolsep}{4pt}
\begin{tabular}{@{}lrrrcrrrr@{}}
\toprule
Project & $\hat c$ & $\hat m$ & $\hat\rho$ & 95\% interval & $T_c/T_s$ & Median current & Median exposed & $\hat\rho_{\text{broad}}$ \\
\midrule
textual & 4.22 & 1.30 & 0.31 & [0.22, 0.42] & 0.39 & 12 & 74 & 0.24 \\
sqlalchemy & 5.68 & 1.86 & 0.33 & [0.27, 0.39] & 0.35 & 19 & 64 & 0.15 \\
rich & 4.29 & 1.48 & 0.34 & [0.27, 0.45] & 0.39 & 11 & 45 & 0.13 \\
xarray & 7.05 & 2.57 & 0.36 & [0.30, 0.45] & 0.40 & 23 & 65 & 0.12 \\
litestar & 5.78 & 2.42 & 0.42 & [0.32, 0.61] & 0.50 & 22 & 50 & 0.27 \\
flask & 2.38 & 1.01 & 0.43 & [0.35, 0.54] & 0.47 & 22 & 92 & 0.34 \\
cattrs & 6.17 & 2.63 & 0.43 & [0.31, 0.56] & 0.49 & 31 & 54 & 0.32 \\
sphinx & 3.14 & 1.55 & 0.49 & [0.44, 0.55] & 0.52 & 29 & 68 & 0.35 \\
aiohttp & 9.66 & 4.84 & 0.50 & [0.42, 0.59] & 0.52 & 8 & 11 & 0.28 \\
pyramid & 2.35 & 1.29 & 0.55 & [0.45, 0.71] & 0.60 & 24 & 33 & 0.34 \\
click & 2.99 & 1.64 & 0.55 & [0.40, 0.77] & 0.59 & 24 & 44 & 0.40 \\
dask & 1.90 & 1.17 & 0.61 & [0.48, 0.78] & 0.70 & 60 & 109 & 0.49 \\
celery & 4.16 & 2.68 & 0.64 & [0.57, 0.74] & 0.67 & 20 & 34 & 0.47 \\
structlog & 2.39 & 1.68 & 0.70 & [0.53, 0.92] & 0.78 & 81 & 97 & 0.56 \\
starlette & 2.63 & 1.95 & 0.74 & [0.57, 0.99] & 0.79 & 63 & 45 & 0.70 \\
httpx & 3.33 & 2.48 & 0.75 & [0.50, 1.11] & 0.81 & 28 & 23 & 0.49 \\
pydantic & 7.03 & 5.57 & 0.79 & [0.66, 1.00] & 0.87 & 13 & 24 & 0.57 \\
typer & 0.64 & 0.53 & 0.82 & [0.42, 1.66] & 1.17 & 432 & 391 & 0.70 \\
attrs & 2.96 & 2.56 & 0.87 & [0.62, 1.19] & 0.95 & 78 & 67 & 0.82 \\
marshmallow & 3.03 & 2.91 & 0.96 & [0.68, 1.35] & 1.04 & 22 & 19 & 0.52 \\
scrapy & 2.60 & 2.77 & 1.07 & [0.92, 1.27] & 1.13 & 46 & 43 & 0.60 \\
falcon & 2.02 & 2.70 & 1.33 & [0.95, 1.94] & 1.47 & 50 & 43 & 0.99 \\
anyio & 1.49 & 2.01 & 1.35 & [0.79, 2.21] & 1.48 & 80 & 90 & 1.12 \\
pytest & 1.71 & 2.50 & 1.46 & [1.20, 1.84] & 1.54 & 100 & 49 & 1.27 \\
django-rest-framework & 0.74 & 1.78 & 2.41 & [1.98, 3.00] & 2.49 & 166 & 60 & 1.57 \\
\midrule
Pooled & & & 0.65 & [0.51, 0.85] & & & & \\
Random effects & & & 0.66 & [0.54, 0.81] & & & & \\
\bottomrule
\end{tabular}
\caption{Estimates under the primary definition, ordered by $\hat\rho$. Rates are per page-year. The 95\% intervals are from a block bootstrap over calendar quarters. $T_c/T_s$ is the odds of a page being current rather than exposed. Medians are Kaplan--Meier medians, in days, of current and exposed spells. $\hat\rho_{\text{broad}}$ uses broad class coverage.}
\label{tab:results}
\end{table}

\subsection{Citation density}
\label{sec:strata}

Table~\ref{tab:strata} groups spells by the number of code elements the page cited. Pooled across projects, the exposure rate rises steeply with citation count and the ratio falls. Within projects the picture is different. In Poisson regressions with project fixed effects, the elasticity of the exposure rate with respect to the number of cited elements is \ElastCur{} (95\% interval \ElastCurLo--\ElastCurHi), and that of the repair rate is \ElastSt{} (\ElastStLo--\ElastStHi): pages that cite more code are edited more often, nearly in proportion to how often they are exposed, so that within a project the ratio is close to independent of citation density. The pooled decline in the table therefore reflects differences between projects, in which projects whose pages cite densely also maintain at lower ratios.

\begin{table}[t]
\centering
\small
\begin{tabular}{@{}lrrrr@{}}
\toprule
Elements cited & Page-years & $\hat c$ & $\hat m$ & $\hat\rho$ \\
\midrule
1 & 1{,}051 & 1.39 & 1.05 & 0.76 \\
2--3 & 1{,}412 & 1.73 & 1.40 & 0.81 \\
4--7 & 1{,}492 & 2.48 & 1.56 & 0.63 \\
8--15 & 1{,}383 & 3.64 & 2.17 & 0.60 \\
16+ & 1{,}262 & 7.28 & 3.29 & 0.45 \\
\bottomrule
\end{tabular}
\caption{Pooled rates by the number of code elements cited by the page at the start of the spell.}
\label{tab:strata}
\end{table}

\subsection{Sensitivity}

Table~\ref{tab:sensitivity} reports alternative definitions: broad class coverage; counting documentation sweeps as repairs; counting only edits of three or more lines as repairs; ignoring changes detected in textual-fallback mode; ignoring source commits touching more than thirty files; and treating code and page changes within seven days of each other, in either order, as co-changes. \SensitivityText{}

\begin{table}[t]
\centering
\small
\begin{tabular}{@{}lccc@{}}
\toprule
Definition & Pooled $\hat\rho$ (95\%) & Median $\hat\rho$ & $\hat\rho<1$ \\
\midrule
Primary (narrow coverage) & 0.65 [0.51, 0.85] & 0.64 & 20 \\
Broad class coverage & 0.45 [0.35, 0.60] & 0.49 & 22 \\
Sweeps count as repairs & 0.81 [0.63, 1.08] & 0.76 & 18 \\
Repairs of $\geq 3$ lines only & 0.47 [0.38, 0.61] & 0.44 & 23 \\
Fallback-mode changes ignored & 0.65 [0.52, 0.85] & 0.70 & 20 \\
Bulk source commits ignored & 0.71 [0.56, 0.92] & 0.70 & 20 \\
Seven-day co-change window & 0.73 [0.58, 0.95] & 0.79 & 18 \\
\bottomrule
\end{tabular}
\caption{Pooled ratio (two-stage block bootstrap interval), median project ratio and number of projects with $\hat\rho<1$ under alternative definitions.}
\label{tab:sensitivity}
\end{table}

\subsection{Change over time}

The pooled ratio by calendar year is shown in Figure~\ref{fig:time} (left). Pooled over 2009--2018 it is \RhoEarly{}, and over 2019--2026 \RhoLate{}; the yearly series fluctuates without a clear trend. Because the composition of the corpus changes over the period, we also compare periods within projects: of the \NWithin{} projects with at least twenty exposures in each period, \NWithinDecline{} have a lower ratio in the later one. An earlier version of this analysis, which resolved all links against the most recent code, reported a marked decline; that decline was an artefact of the linkage, and the placebo test above is the check that the present estimator does not reproduce it.

\subsection{Spell durations}

\begin{figure}[t]
\centering
\includegraphics[width=0.45\textwidth]{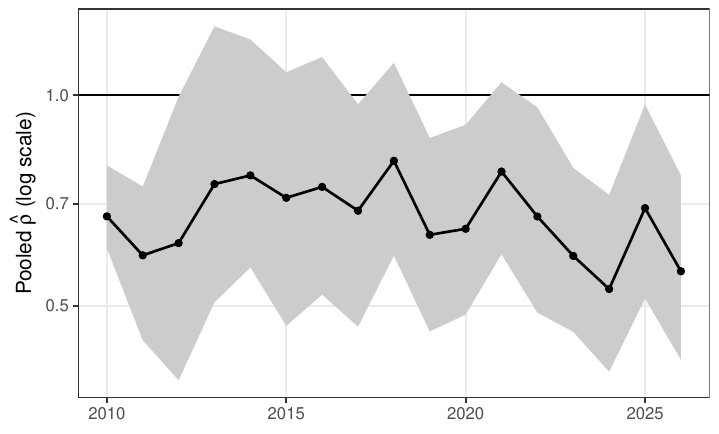}\hfill
\includegraphics[width=0.52\textwidth]{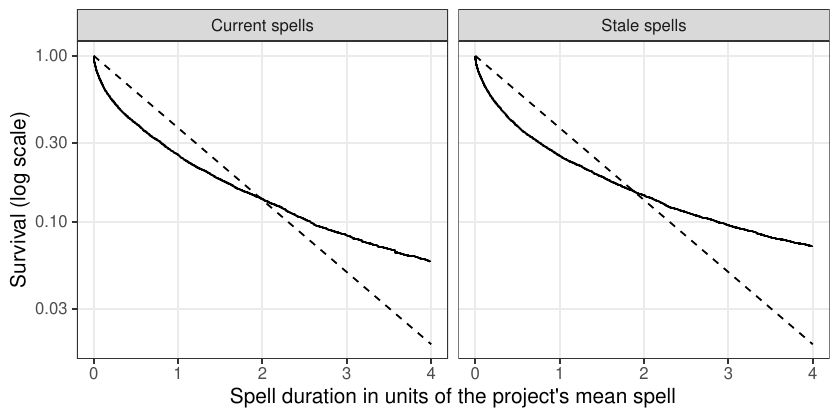}
\caption{Left: pooled ratio by calendar year with 95\% bootstrap intervals over projects, for years with at least five projects. Right: Kaplan--Meier survival of current and exposed spells in units of each project's mean spell; the dashed line is the exponential.}
\label{fig:time}
\end{figure}

Durations of both current and exposed spells have strongly decreasing hazards (Figure~\ref{fig:time}, right), with fitted Weibull shapes \WeibullCurrent{} and \WeibullStale{} against 1 for constant hazards. Pages differ in their exposure, and a mixture of exponentials always has a decreasing hazard. The ratio estimators remain exposure-weighted rates, but the half-life $(\ln 2)/\hat c$ of Proposition~\ref{prop:halflife} overstates the typical time to exposure, which is why we report Kaplan--Meier medians instead.

\subsection{Validation}
\label{sec:validation}

We drew \ValN{} exposure events at random, stratified by era (up to 2014, 2015--2020, 2021--2026), and for each inspected the change to the cited element and the text of the page around the citation. Each was classified on two questions: is the change behavioural, and does it bear on what the page says? \ValBehav{} of \ValN{} (\ValBehavPct\%; Wilson 95\% interval \ValBehavLo--\ValBehavHi\%) were behavioural, and \ValBears{} (\ValBearsPct\%; \ValBearsLo--\ValBearsHi\%) bore on the page's content. \ValEraText{} Three of the sampled exposures were on a release-notes page that the exclusion list had missed; the list was corrected and the project re-run before the estimates reported here.

To estimate what the change detector misses, we drew \SupN{} cases in which a cited element's raw syntax tree changed but its normalised tree did not. In none of them had normalisation discarded a behavioural change to the cited element ($\SupBehav/\SupN$); the changes were to docstrings, annotations, formatting and comments. In two cases the same commit made behavioural changes to methods of a cited class, which narrow coverage excludes by design and broad coverage includes. To estimate what the linkage misses, we took \RecallPages{} randomly chosen pages linked at the most recent commit, listed the package elements named in them by cross-reference roles of any form, dotted names and imports, and checked which the linkage had found: of \RecallTotal{} references, it found \RecallFound{} (\RecallPct\%). The misses were module-level objects such as request proxies, names defined in more than one module, module mentions, and project-specific role prefixes.

All classifications were made by a single rater, an AI assistant (Claude, Anthropic) working under the author's direction, and agreement with a human rater has not been measured. The samples and classifications are included in the replication package, with a blank sheet for a second rater.

Taking the share of exposures that bear on the page as an estimate of $\pi$, Proposition~\ref{prop:partial} implies that a project at the median observed ratio is below the persistence threshold only if a misleading page costs a reader more than about \RequiredBA{} times what a current page saves (\RequiredBALo--\RequiredBAHi{} across the interval for $\pi$). The same calculation for the project with the lowest ratio gives \RequiredBAMin.

\subsection{Network structure}

Links between pages, as we extract them (explicit links and Sphinx \texttt{:doc:} roles, not \texttt{:ref:} labels or tables of contents), are sparse: the median mean out-degree among linked pages is \MedianDegree, the largest \MaxDegree{}, for \MaxDegreeRepo. By Proposition~\ref{prop:network}, contagion would raise the threshold by $\beta\bar k\,b/(a+b)$, which at these degrees is small unless $\beta$ is large.

\section{Practical implications}
\label{sec:practice}

The results bear on how documentation is budgeted, written and justified. We set out four uses, in increasing order of the effort they require.

\paragraph{Budgeting maintenance.} The maintenance ratio and the share of linked time pages spend exposed can be computed for any module, team or repository from its history alone, with no instrumentation and no change to how anyone works. Unlike counts of pages or coverage of docstrings, they measure upkeep rather than volume: a module with extensive documentation and a ratio well below that of its peers is accumulating exposure that its readers will eventually pay for. Proposition~\ref{prop:network} indicates where maintenance effort matters most. Contagion acts along links, so a page that many others depend on, such as an architecture overview or a glossary, raises the maintenance requirement of everything that cites it. Such pages warrant upkeep in proportion to how much depends on them, not to their length.

\paragraph{Writing documentation that lasts.} Generated reference pages cannot drift from the code, because they are produced from its own docstrings; that is why they are excluded from the measurement (Section~\ref{sec:estimation}). Hand-written pages are exposed at a rate that rises with the number of code elements they cite (Section~\ref{sec:strata}). The practical rule is a division of labour: volatile detail, such as signatures, parameters and defaults, belongs in docstrings and the reference pages generated from them, and hand-written prose belongs to concepts, rationale and worked examples, which change slowly, linking to the reference rather than restating it. Pages that record decisions and rejected alternatives describe no code, so they do not drift in this sense at all, and no measure derived from the codebase can see their value (Section~\ref{sec:value}).

\paragraph{Deciding what documentation is worth.} The reader experiment proposed in Section~\ref{sec:open} is also a business case. Timing how long new joiners take to reach working understanding of a module with current, outdated or no documentation measures documentation value directly, in coles, and estimates the harm-to-benefit ratio $b/a$ that places the persistence threshold. Together with the maintenance ratio from version control, it answers whether a body of documentation pays for itself, and how fast it must be maintained to go on doing so.

\paragraph{Comparing practice within an organisation.} Because exposure and repair are attributed to pages, and pages and commits to their authors and owners, the same estimates can compare modules maintained under different practices, or by different people, within one organisation. The cole is named after one such practitioner; whether pages maintained by an individual or a team that is known for its documentation really do sit at a higher maintenance ratio is a question the estimator can answer for any organisation willing to run it on its own history. Such comparisons need the caution of Section~\ref{sec:strata}, since differences in citation density between modules confound differences in maintenance between their owners.

\section{Threats to validity}
\label{sec:threats}

\paragraph{Construct validity.} The observable is exposure to behavioural change and the response to it, not inaccuracy and correction. The validation shows that most exposures do not bear on what the page says, so exposure greatly overstates the rate at which pages become misleading. Repair is any non-sweep edit, whether or not it addresses the exposure. Linkage misses references that are not in a recognised form; the recall check quantifies this for a small sample only.

\paragraph{Internal validity.} The linkage patterns, normalisation rules and exclusion lists were developed on this corpus, partly in response to an independent critical reading of an earlier version and to the validation samples, so their performance on other projects is untested. First-parent history dates changes by when they reached the mainline; in projects with long-lived branches this can delay exposures and repairs together. Intervals account for clustering within quarters but not across them, and the Weibull fits and regressions treat spells as independent.

\paragraph{External validity.} The projects are popular, mature, volunteer-maintained Python libraries with dedicated documentation, chosen without a sampling frame. Only pages that cite code in recognised forms are measured.

\paragraph{Model validity.} The threshold belongs to a homogeneous mean-field model with additive value. The parameters that place it, $b/a$, $\kappa$ (or $\beta$) and $\pi$, concern readers and are not observed. The empirical results that do not depend on them are the exposure and repair rates, their dependence on citation density and their change over time. Whether any project is below the threshold depends on them entirely.

\section{Open problems}
\label{sec:open}

\paragraph{Readers.} The parameters that place the threshold can be measured only with readers. A randomised study in which new readers receive current, outdated or no documentation for the same module would estimate $b/a$; one that varies the currency of a glossary while holding other pages fixed would estimate the form and strength of contagion; and coding which code changes make which passages misleading would estimate $\pi$ more directly than our validation does.

\paragraph{Passage-level linkage.} Linking passages rather than pages to code elements would remove most of the dependence on citation density and bring the observable closer to the model's notion of a misleading page.

\paragraph{Beyond first order and beyond additivity.} Proposition~\ref{prop:network} is a first-order result. Whether higher-order network structure matters in practice, and whether a $2$-additive value functional can produce bistability, in which the same maintenance ratio admits both persistence and collapse depending on the initial state, are open.

\section{Conclusion}

In the model, documentation keeps positive value if and only if it is maintained faster than a threshold multiple of the rate at which its code changes, and that multiple rises with the interdependence of documents. Version control can measure how often pages are exposed to change in the code they cite and how often they are edited afterwards. In \NIncluded{} Python projects the two rates are of similar order, pages spend somewhat more than half their linked time exposed, and the ratio shows no clear trend over time. Version control cannot measure how much a misleading page costs a reader, how many exposed pages actually mislead, or how staleness spreads between pages, and these decide whether documentation survives. On the evidence of a small validation sample, most exposures are harmless, and the data are consistent with documentation persisting in every project studied unless misleading pages are very costly. Measuring that cost is the next step.

\section*{Data availability}

The estimator, analysis scripts, per-project outputs, placebo runs, and validation samples with their classifications and blank second-rater sheets are available at \url{https://github.com/leznikm8/documentation-persistence}.

\section*{Acknowledgements}

The author thanks William Cole, after whom the unit is named. The empirical pipeline was developed and run, and the validation samples classified, with the assistance of an AI model (Claude, Anthropic); an independent critical reading of an earlier version by a separate instance of the same model identified the linkage and inference problems corrected here.


\begin{thebibliography}{99}\small

\bibitem{aghajani2019}
E.~Aghajani, C.~Nagy, O.~L. Vega-M\'arquez, M.~Linares-V\'asquez, L.~Moreno, G.~Bavota and M.~Lanza, `Software documentation issues unveiled', in \emph{Proceedings of the 41st International Conference on Software Engineering (ICSE)}, IEEE/ACM, 2019, pp.~1199--1210. doi:10.1109/ICSE.2019.00122.

\bibitem{aghajani2020}
E.~Aghajani, C.~Nagy, M.~Linares-V\'asquez, L.~Moreno, G.~Bavota, M.~Lanza and D.~C. Shepherd, `Software documentation: the practitioners' perspective', in \emph{Proceedings of the 42nd International Conference on Software Engineering (ICSE)}, ACM, 2020, pp.~590--601. doi:10.1145/3377811.3380405.

\bibitem{chakrabarti2008}
D.~Chakrabarti, Y.~Wang, C.~Wang, J.~Leskovec and C.~Faloutsos, `Epidemic thresholds in real networks', \emph{ACM Transactions on Information and System Security} 10(4), 2008, pp.~1--26. doi:10.1145/1284680.1284681.

\bibitem{choquet1954}
G.~Choquet, `Theory of capacities', \emph{Annales de l'Institut Fourier} 5, 1954, pp.~131--295.

\bibitem{dagenais2010}
B.~Dagenais and M.~P. Robillard, `Creating and evolving developer documentation: understanding the decisions of open source contributors', in \emph{Proceedings of the 18th ACM SIGSOFT International Symposium on Foundations of Software Engineering (FSE)}, ACM, 2010, pp.~127--136. doi:10.1145/1882291.1882312.

\bibitem{dagenais2014}
B.~Dagenais and M.~P. Robillard, `Using traceability links to recommend adaptive changes for documentation evolution', \emph{IEEE Transactions on Software Engineering} 40(11), 2014, pp.~1126--1146.

\bibitem{efron1979}
B.~Efron, `Bootstrap methods: another look at the jackknife', \emph{Annals of Statistics} 7(1), 1979, pp.~1--26.

\bibitem{fluri2007}
B.~Fluri, M.~W\"ursch and H.~C. Gall, `Do code and comments co-evolve? On the relation between source code and comment changes', in \emph{Proceedings of the 14th Working Conference on Reverse Engineering (WCRE)}, IEEE, 2007, pp.~70--79. doi:10.1109/WCRE.2007.21.

\bibitem{fluri2009}
B.~Fluri, M.~W\"ursch, E.~Giger and H.~C. Gall, `Analyzing the co-evolution of comments and source code', \emph{Software Quality Journal} 17, 2009, pp.~367--394. doi:10.1007/s11219-009-9075-x.

\bibitem{grabisch1997}
M.~Grabisch, `$k$-order additive discrete fuzzy measures and their representation', \emph{Fuzzy Sets and Systems} 92(2), 1997, pp.~167--189.

\bibitem{kaplan1958}
E.~L. Kaplan and P.~Meier, `Nonparametric estimation from incomplete observations', \emph{Journal of the American Statistical Association} 53(282), 1958, pp.~457--481.

\bibitem{lehman1980}
M.~M. Lehman, `Programs, life cycles, and laws of software evolution', \emph{Proceedings of the IEEE} 68(9), 1980, pp.~1060--1076.

\bibitem{lethbridge2003}
T.~C. Lethbridge, J.~Singer and A.~Forward, `How software engineers use documentation: the state of the practice', \emph{IEEE Software} 20(6), 2003, pp.~35--39. doi:10.1109/MS.2003.1241364.

\bibitem{pastorsatorras2001}
R.~Pastor-Satorras and A.~Vespignani, `Epidemic spreading in scale-free networks', \emph{Physical Review Letters} 86(14), 2001, pp.~3200--3203.

\bibitem{ratol2017}
I.~K. Ratol and M.~P. Robillard, `Detecting fragile comments', in \emph{Proceedings of the 32nd IEEE/ACM International Conference on Automated Software Engineering (ASE)}, IEEE, 2017, pp.~112--122. doi:10.1109/ASE.2017.8115624.

\bibitem{schmeidler1989}
D.~Schmeidler, `Subjective probability and expected utility without additivity', \emph{Econometrica} 57(3), 1989, pp.~571--587.

\bibitem{tan2024}
W.~S. Tan, M.~Wagner and C.~Treude, `Detecting outdated code element references in software repository documentation', \emph{Empirical Software Engineering} 29, 2024, article~5. doi:10.1007/s10664-023-10397-6.

\bibitem{uddin2015}
G.~Uddin and M.~P. Robillard, `How API documentation fails', \emph{IEEE Software} 32(4), 2015, pp.~68--75.

\bibitem{vanmieghem2012}
P.~Van Mieghem and E.~Cator, `Epidemics in networks with nodal self-infection and the epidemic threshold', \emph{Physical Review E} 86, 2012, 016116.

\bibitem{wang2003}
Y.~Wang, D.~Chakrabarti, C.~Wang and C.~Faloutsos, `Epidemic spreading in real networks: an eigenvalue viewpoint', in \emph{Proceedings of the 22nd International Symposium on Reliable Distributed Systems (SRDS)}, IEEE, 2003, pp.~25--34. doi:10.1109/RELDIS.2003.1238052.

\bibitem{wen2019}
F.~Wen, C.~Nagy, G.~Bavota and M.~Lanza, `A large-scale empirical study on code-comment inconsistencies', in \emph{Proceedings of the 27th International Conference on Program Comprehension (ICPC)}, IEEE/ACM, 2019, pp.~53--64. doi:10.1109/ICPC.2019.00019.

\bibitem{zhou2017}
Y.~Zhou, R.~Gu, T.~Chen, Z.~Huang, S.~Panichella and H.~C. Gall, `Analyzing APIs documentation and code to detect directive defects', in \emph{Proceedings of the 39th International Conference on Software Engineering (ICSE)}, IEEE/ACM, 2017, pp.~27--37. doi:10.1109/ICSE.2017.11.

\end{thebibliography}
\end{document}